# Interchain-coupling-controlled charge density wave and superconductivity in $Nb_6S_6$ atomic wires

Xing Wei, Minxin Zeng, Kaichan Zhong, Jijun Zhao, and Si Zhou[*]

**ABSTRACT**: One-dimensional atomic wires, with simple Fermi-surface topology and strong electron-phonon coupling, are ideal platforms for understanding charge density wave (CDW) and its competition with other quantum phases. Motivated by experimentally observed CDW order in niobium chalcogenide atomic wires, we theoretically identify a trimerized CDW superstructure in $Nb_6S_6$. We show that the CDW instability in a single $Nb_6S_6$ chain is driven mainly by strong electron-phonon coupling rather than conventional Fermi-surface nesting. As dimensionality increases from single chains to few-chain bundles, and further to monolayers and bulk crystals, the CDW order is gradually suppressed, accompanied by a reduced band gap. This collapse originates from enhanced interchain hopping, which increases electron itinerancy and promotes superconductivity. Moreover, Li intercalation stabilizes the bulk lattice and produces strong electron-phonon coupling, yielding a superconducting critical temperature of $T_c$ = 4.9 K. These results demonstrate tunable CDW-superconductivity competition via interchain coupling.

The physics of one-dimensional (1D) systems has long captivated the condensed-matter community, as the reduction in dimensionality fundamentally amplifies electron-electron correlations and electron-phonon interactions, giving rise to diverse quantum phases, including Tomonaga-Luttinger liquids, Wigner crystals, Mott insulators, and charge density wave (CDW) [1–7]. As a hallmark of 1D physics, CDW order couples electronic and lattice degrees of freedom [8]. The simplified Fermi-surface topology of 1D systems facilitates identifying the microscopic origin of CDW formation and provides an ideal platform for exploring its dimensional evolution and competition with superconductivity [9,10].

Single $M_6X_6$ atomic wires (typically M = Mo, W; X = S, Se, Te) are genuine 1D materials with atomically precise, well-saturated structures [11,12]. They can be encapsulated in carbon nanotubes and assembled through van der Waals (vdW) interactions [13–17]. Structurally, six metal atoms form a triangular-prismatic core surrounded by a hexagonal chalcogen shell, giving a double-walled tube-like geometry. This complex framework yields richer electronic and phononic structures than ideal monoatomic chains [18,19]. Beyond Mo and W, many transition metals are predicted to form stable $M_6X_6$ wires, most of which are metallic [20], providing favorable conditions for Fermi-surface instabilities and possible CDW formation.

Incommensurate CDW order has been observed in double $W_6Te_6$ chains, accompanied by picometer scale lattice distortions and coherence peak gaps, while vdW stacking progressively suppresses the CDW as the number of chains increases [21,22]. CDW order has also been reported in $Mo_6Se_6$ bundles, whereas isolated chains are destabilized by the phason-polaron effect [23]. More recently, single $Nb_6Te_6$ chains on bilayer graphene were found to exhibit substrate orientation dependent $3 \times 1$ and zigzag CDW patterns, with double chains retaining charge modulation and trimerization [24]. These results highlight the strong sensitivity of CDW order in $M_6X_6$ wires to interchain coupling. However, the microscopic origin of the CDW and its dimensional suppression remain unresolved, motivating a systematic study of how interchain coupling governs CDW evolution and its competition with superconductivity.

Here, we systematically investigate CDW formation and dimensional evolution in $Nb_6S_6$ atomic wires. The trimerized CDW structure is identified from the soft phonon mode, and its microscopic origin is resolved through analyses of Lindhard susceptibility and phonon linewidths. We further examine the associated structural, bonding, and electronic reconstruction, and track the CDW evolution from single chains to few-chain bundles, monolayers, and bulk crystals. Increasing interchain coupling progressively suppresses the CDW and drives the system toward metallicity. Finally, we explore superconductivity in bulk $Nb_6S_6$-based compounds and clarify the key role of Nb-derived states in enhancing the superconducting critical temperature.

Density-functional theory (DFT) calculations were performed using the Vienna ab initio Simulation Package (VASP) [25] with the projector-augmented wave method [26] and the PBE functional [27]. A plane-wave cutoff of 550 eV and a vacuum spacing of 20 Å were adopted for isolated chains. The Brillouin zones of the non-CDW and CDW phases were sampled using $1 \times 1 \times 7$ and $1 \times 1 \times 3$ k-point meshes, respectively. The effect of electronic correlation was examined using a Hubbard U of up to 5 eV for Nb, while interchain vdW interactions were described by the DFT-D3 correction [28,29]. Electron-phonon coupling and phonons were calculated within density-functional perturbation theory using Quantum ESPRESSO [30] with norm-conserving pseudopotentials [31]. Wave-function and charge-density cutoffs of 80 and 320 Ry were used, and the electron occupations were treated using the Methfessel–Paxton scheme [32] with a smearing width of 0.0005 Ry. For the non-CDW phase, $1 \times 1 \times 16$ k- and $1 \times 1 \times 8$ q-point meshes were employed, while $1 \times 1 \times 8$ and $1 \times 1 \times 4$ meshes were used for the CDW phase.

Motivated by the recent observation of CDW order in $Nb_6Te_6$ atomic wires, we focus on $Nb_6S_6$ as a representative 1D niobium chalcogenide, which exhibits similar CDW characteristics in our calculations (Fig. S1). The lighter S atoms make $Nb_6S_6$ a cleaner platform for examining the CDW mechanism with weaker spin-orbit and mass effects. The optimized non-CDW $Nb_6S_6$ chain has $C_2h$ symmetry, lower than the $D_3d$ symmetry of $Mo_6S_6$ [33]. As shown in Fig. 1a, it consists of a distorted $Nb_6$ octahedron capped by six S atoms, forming two staggered hexagonal layers along the chain axis. Each Nb atom is fourfold coordinated by S. The lattice constant is 4.53 Å, with Nb–Nb and Nb–S bond lengths of 2.76–2.92 and 2.47–2.59 Å, respectively.

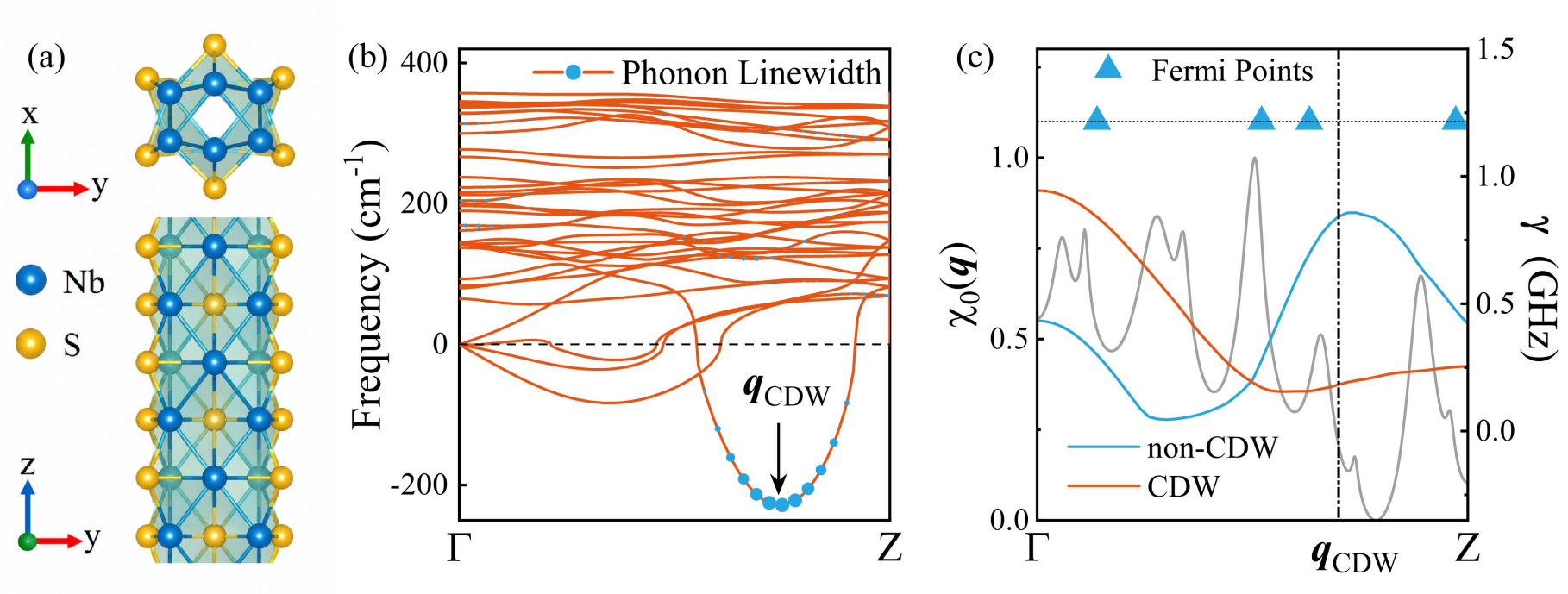

FIG. 1. (a) Atomic structure of $Nb_6S_6$ single atomic wire in the non-CDW phase. (b) Its phonon dispersion and phonon linewidth (blue circles). (c) Left axis: the real part of the bare static Lindhard charge susceptibility $\chi_0(\boldsymbol{q})$ (black lines) of $Nb_6S_6$ atomic wire in the non-CDW phase. The blue triangle symbols above the plot indicate the Fermi points, and the vertical dashed line shows $\boldsymbol{q}_{CDW}$. Right axis: phonon linewidth of the non-CDW and CDW phases.

The phonon dispersion of the $Nb_6S_6$ single chain exhibits a pronounced imaginary branch near $\boldsymbol{q}_{CDW} \approx 2/3–3/4$ along Γ–Z, signaling a strong CDW instability (Fig. 1b). The atomic displacement pattern of the corresponding soft mode is shown in Fig. S2, featuring transverse motions of Nb atoms and longitudinal motions of S atoms. In particular, opposite Nb atoms move inward and outward, characteristic of a Peierls-type lattice distortion. The softening near $\boldsymbol{q}_{CDW} \approx 2/3$ favors a threefold superstructure, consistent with the experimentally observed $1 \times 1 \times 3$ CDW phase of $Nb_6Te_6$ [24]. Although a commensurate distortion associated with $\boldsymbol{q}_{CDW} \approx 3/4$ can be accommodated in an eightfold supercell, it is higher in energy by 0.06 eV/f.u. than the threefold phase. We therefore focus on the energetically favored threefold CDW configuration.

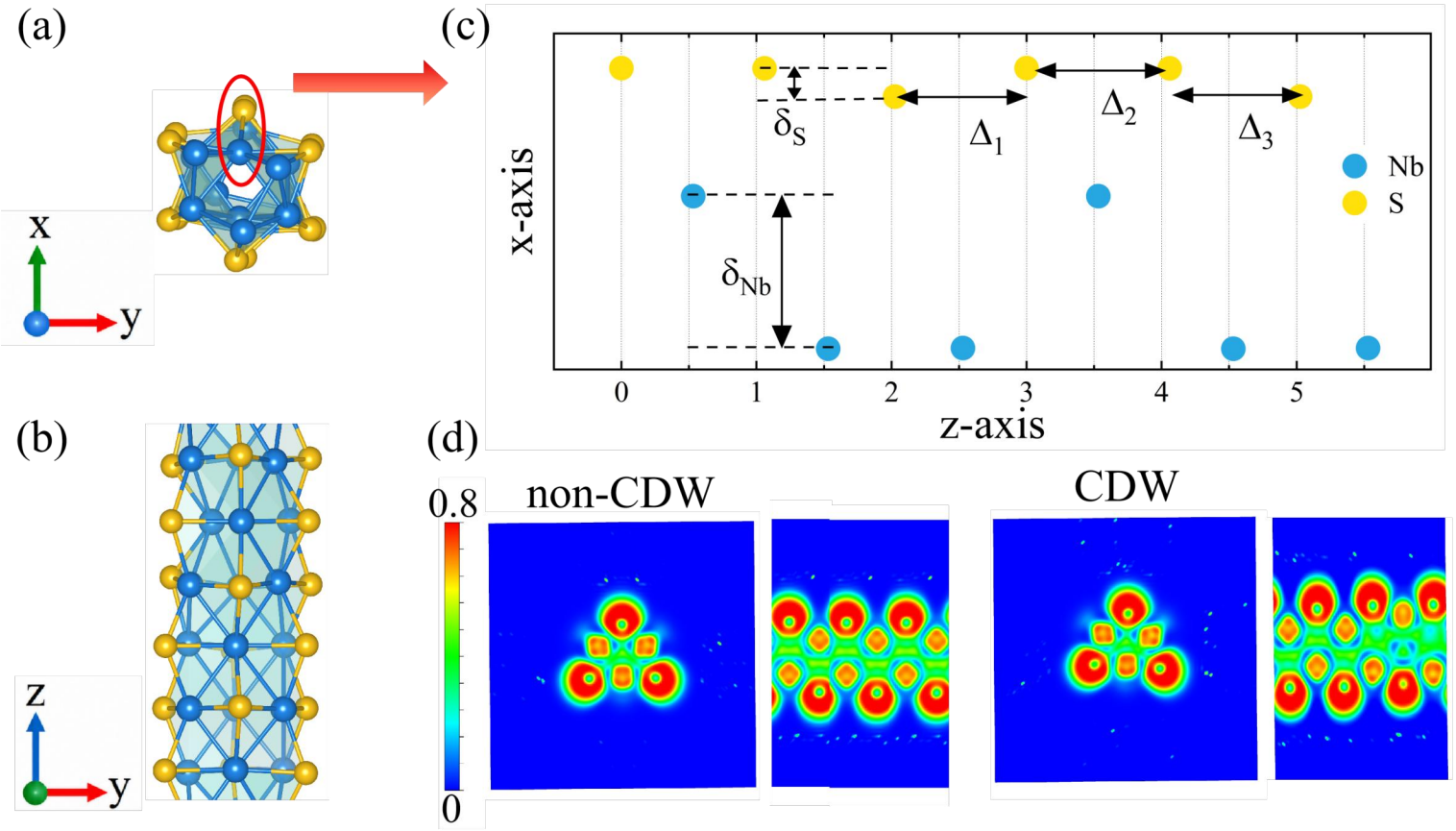

FIG. 2. (a, b) Atomic structure of $Nb_6S_6$ single atomic wire in the CDW phase. (c) Projected atomic positions in the *x-z* plane for a column of Nb and S atoms along the chain, as enclosed by the red ellipse in (a). (d) Top and side views of ELF maps for non-CDW and CDW phases of $Nb_6S_6$ single atomic wire. The color bar represents the ELF value.

To determine the CDW structure of $Nb_6S_6$, we constructed a $1 \times 1 \times 3$ supercell and initialized the distortion using the soft-mode eigenvector at $\boldsymbol{q}_{CDW}$. Full relaxation without symmetry constraints yields a low-symmetry CDW phase lower in energy by 50.7 meV/f.u. than the non-CDW structure. As shown in Fig. S3, the most prominent structural signature is a 60° rotation of the $Nb_6$ octahedron in one $Nb_6S_6$ unit, while the other two units remain nearly unchanged. As shown in Fig. 2c, one Nb atom undergoes a large radial displacement of $\delta_{Nb} = 0.9$ Å, whereas S shows a smaller radial displacement of $\delta_S = 0.2$ Å but pronounced axial modulation, with S–S distances of $\Delta_1 = 4.44$ Å, $\Delta_2 = 4.84$ Å, and $\Delta_3 = 4.39$ Å. Thus, the CDW reconstruction is dominated by radial Nb and axial S displacements, consistent with the soft-mode eigenvector.

The bonding evolution across the CDW transition is revealed by the electron localization function (ELF) in Fig. 2d, where ELF values approaching 1 and 0 correspond to localized and delocalized electrons, respectively [34]. In the non-CDW phase, electrons are strongly localized around the atomic sites with depleted Nb–S interstitial regions, indicating predominantly ionic Nb–S bonding with charge localized on S atoms. In contrast, partial ELF delocalization between neighboring Nb atoms reflects metallic Nb–Nb bonding. Upon CDW formation, the ELF between the largely displaced Nb atom and its neighbors is markedly reduced, producing an alternating localization–delocalization pattern along the Nb–Nb bonds. This threefold modulation of bonding character mirrors the CDW superstructure and associated charge redistribution. The locally reduced ELF further indicates weakened metallic Nb–Nb bonding and suppressed electronic itinerancy in the CDW phase.

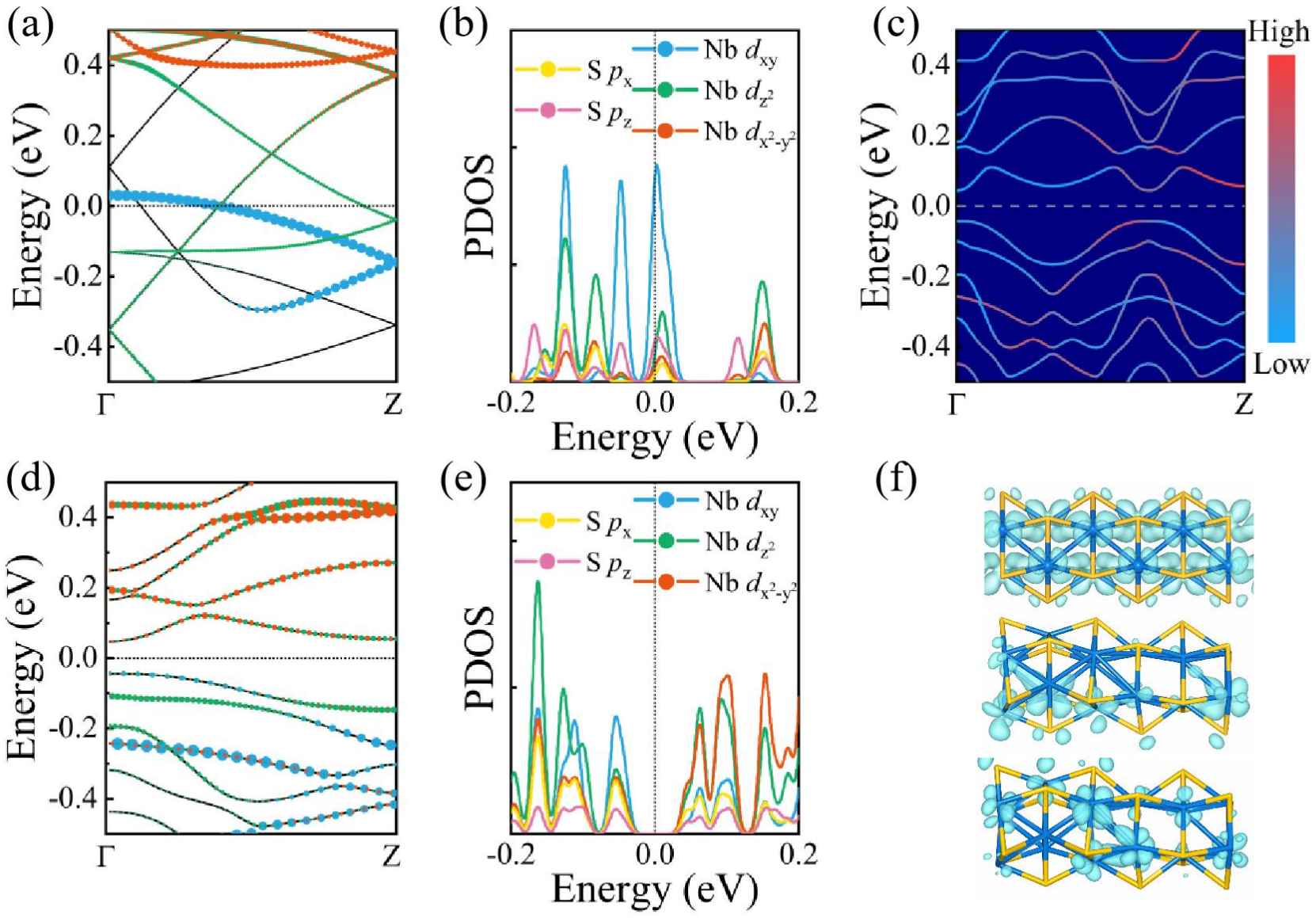

FIG. 3. (a, b) Projected electronic band structure and density of states for $Nb_6S_6$ single atomic wire in the non-CDW phase, respectively. (c) Unfolded band structure of CDW-phase to the $Nb_6S_6$ unit cell. The color reflects the spectral weights of the expanded state. (d, e) Projected electronic band structure and density of states for $Nb_6S_6$ single atomic wire in the CDW phase, respectively. (f) Partial charge densities of the states at the Fermi level for the non-CDW phase (top panel), and those of CBM (middle panel) and VBM (bottom panel) for the CDW-phase of $Nb_6S_6$ atomic wire.

The $Nb_6S_6$ single chain undergoes pronounced electronic reconstruction across the CDW transition. In the non-CDW phase, several metallic bands crossing the Fermi level are dominated by $4d_{xy}$ and $4d_{z^2}$ orbitals, weakly hybridized with S $3p_x$ and $3p_z$ states, respectively (Figs. 3a and b). The high structural symmetry suppresses hybridization among different Nb 4*d* components, leaving the metallic state susceptible to a Peierls-type instability. Upon CDW formation, radial Nb displacements lower the symmetry and enhance *d–d* hybridization, reconstructing the band-edge states and opening a direct gap of 88.7 meV at Γ. The unfolded band structure of CDW-phase (Fig. 3c) retains this gap and reconstructs the original metallic states, confirming that the gap originates from CDW-induced orbital hybridization rather than superlattice zone folding.

The partial charge density distributions further reveal the electronic evolution across the CDW transition (Fig. 3f). In the non-CDW phase, the states near the Fermi level are mainly distributed on Nb atoms, with appreciable charge accumulation between neighboring Nb atoms, highlighting the role of Nb–Nb interactions in supporting electron itinerancy. Such delocalized Nb-centered states make the system susceptible to Peierls instability, since lattice distortions modifying Nb–Nb separations can disrupt this electronic channel and open a gap. In the CDW phase, the charge density along the $Nb_6$ framework becomes markedly localized, with reduced continuity between neighboring Nb atoms, indicating weakened Nb–Nb electronic coupling and suppressed metallicity. DFT+$U$ calculations further show that the CDW band structure is nearly unchanged up to $U = 5$ eV, while the gap increases only from 88.7 to 122.5 meV (Fig. S4 and Table S1). Thus, the band renormalization and gap opening mainly originate from CDW-driven lattice distortion rather than strong on-site Coulomb correlation.

To clarify the microscopic origin of the CDW instability in the $Nb_6S_6$ atomic wire, we examined both the bare electronic charge response and the momentum dependence of the electron-phonon interaction in the non-CDW phase.

Within the constant matrix element approximation, the real part of the bare static Lindhard charge susceptibility $\chi_0(\boldsymbol{q})$ is evaluated as [7,35]

$$\chi_0(\boldsymbol{q}) = - \frac{1}{N_k} \sum_{mn\boldsymbol{k}} \frac{f(\varepsilon_{n,\boldsymbol{k}})-f(\varepsilon_{n,\boldsymbol{k+q}})}{\varepsilon_{n,\boldsymbol{k}}-\varepsilon_{n,\boldsymbol{k+q}}+i\eta}, \qquad (1)$$

where $\varepsilon_{n,\boldsymbol{k}}$ is the energy of the $n^{\text{th}}$ band at wavevector $\boldsymbol{k}$, $f(\varepsilon)$ is the Fermi–Dirac distribution function, $N_k$ is the number of sampled $\boldsymbol{k}$ points, and $\boldsymbol{q}$ is the transferred wave vector. The static bare charge susceptibility was evaluated from the real part of the retarded Lindhard response using a broadening of $\eta = 0.02$ eV at $T = 50$ K. As shown in Fig. 1c, $\chi_0(\boldsymbol{q})$ shows no enhancement near $\boldsymbol{q}_{\text{CDW}}$, consistent with the absence of a dominant nesting vector in the Fermi-point distribution. Unlike an ideal 1D metal with a single nesting vector $\boldsymbol{q} = 2\boldsymbol{k}_{\text{F}}$, $Nb_6S_6$ has several bands crossing the Fermi level, producing multiple inequivalent Fermi points and distinct intra- and interband scattering channels. Their contributions are therefore distributed over a broad momentum range rather than concentrated at $\boldsymbol{q}_{\text{CDW}}$. Thus, the CDW instability cannot be explained by a pure Fermi-surface-nesting mechanism and is more likely governed by momentum-dependent electron-phonon coupling.

To quantify the strength of electron-phonon coupling (EPC) for a given phonon mode, we analyze the phonon linewidth expressed as [36]

$$\gamma_{v,\boldsymbol{q}} = 2\pi\omega_{v,\boldsymbol{q}} \sum_{ij} \int \frac{\mathrm{d}^3\boldsymbol{k}}{\Omega_{\text{BZ}}} \left|\mathrm{g}_{v,\boldsymbol{q}}(\boldsymbol{k}, i, j)\right|^2 \delta\left(\varepsilon_{i,\boldsymbol{q}} - E_F\right)\delta\left(\varepsilon_{j,\boldsymbol{k+q}} - E_F\right), \qquad (2)$$

where $\omega_{v,\boldsymbol{q}}$ is the phonon frequency of branch $v$ at wavevector $\boldsymbol{q}$; $\mathrm{g}_{v,\boldsymbol{q}}(k, i, j)$ is the electron-phonon matrix element. A large $\gamma_{v,\boldsymbol{q}}$ signifies strong electron-phonon scattering involving electronic states at the Fermi level. As shown in Fig. 1c, the non-CDW phase exhibits a pronounced phonon-linewidth maximum near $\boldsymbol{q}_{\text{CDW}}$ along Γ–Z, coinciding with the soft phonon mode and identifying enhanced electron-phonon coupling, rather than Fermi-surface nesting, as the primary CDW driving force. In the $1 \times 1 \times 3$ CDW phase, the phonon spectrum becomes fully stable (Fig. S5), while the linewidth distribution is strongly reconstructed and its dominant peak shifts toward Γ. This residual linewidth mainly reflects intraband scattering within the reconstructed electronic structure and no longer produces a further lattice instability.

Since the phonon linewidth contains contributions from both electron-phonon matrix elements and electronic phase space, we separately analyzed the Fermi-surface nesting function $\xi(\boldsymbol{q})$ and the phase-space-normalized EPC proxy $|\mathrm{g}(\boldsymbol{q})|^2$, which measures the average coupling strength per available scattering channel (definitions in the Supplemental Material). As shown in Fig. S6, $\xi(\boldsymbol{q})$ decreases around $\boldsymbol{q}_{\text{CDW}}$, whereas $|\mathrm{g}(\boldsymbol{q})|^2$ exhibits pronounced peaks nearby. This contrasting momentum dependence demonstrates that the phonon softening at $\boldsymbol{q}_{\text{CDW}}$ originates predominantly from strongly momentum-dependent electron-phonon matrix elements rather than Fermi-surface nesting.

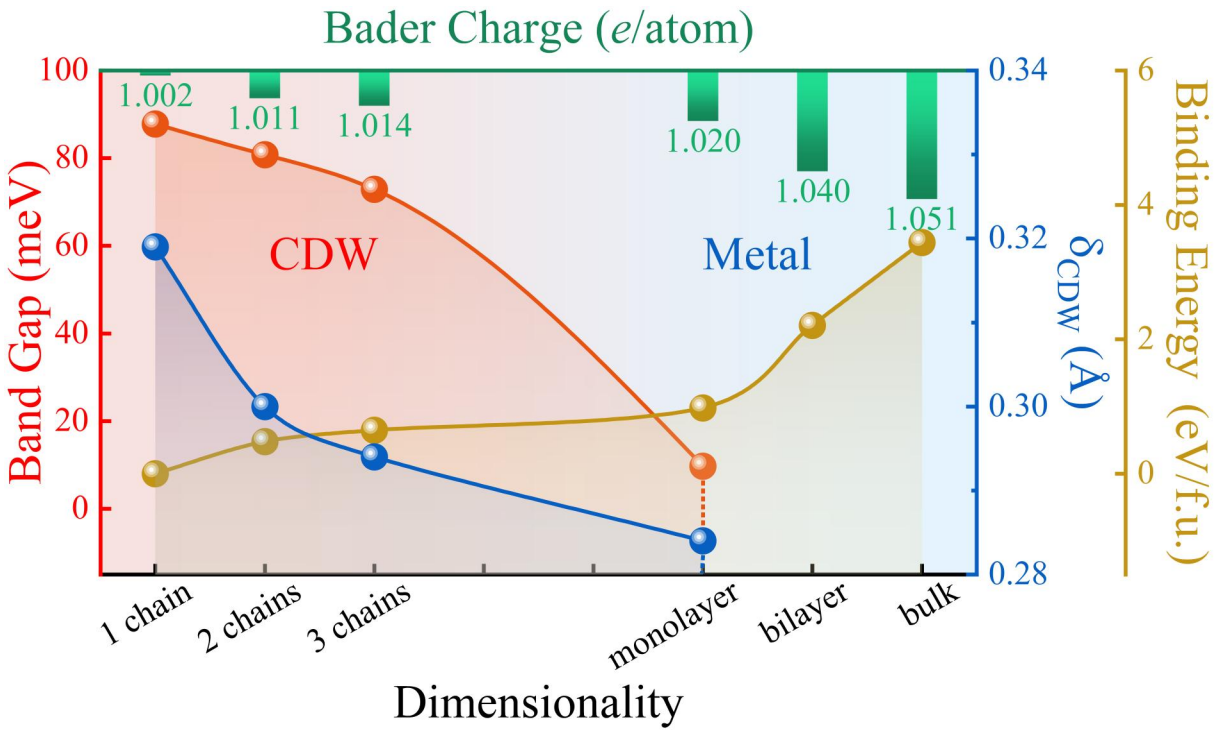

FIG. 4. Evolution of the structural and electronic properties of $Nb_6S_6$-assembled structures with increasing dimensionality. The upper panel shows the CDW distortion amplitude $\delta_{\text{CDW}}$ (left axis) and band gap $E_{\text{g}}$ (right axis). The lower panel shows the interchain binding energy $E_{\text{b}}$ (left axis) and Bader charge (right axis).

Using CDW $Nb_6S_6$ atomic wires as building blocks, we constructed few-chain bundles, monolayers, and bulk crystals. The shortest interchain Nb–S distances are 2.53–2.62 Å, slightly larger than the average intrachain Nb–S bond length of 2.50 Å. Their structures, band structures, phonons, and energetics are summarized in Table S2 and Figs. S7–S9. To quantify the CDW evolution with dimensionality, we use the distortion amplitude $\delta_{\text{CDW}}$ and band gap $E_{\text{g}}$ as structural and electronic order parameters, respectively (see the definition in Supplementary Material). Both decrease monotonically with increasing dimensionality (Fig. 4), indicating progressive suppression of CDW order by interchain coupling. For a single chain, $\delta_{\text{CDW}} = 0.32$ Å and $E_{\text{g}} = 88.7$ meV, for three coupled chains, they decrease to 0.29 Å and 72.9 meV, while $\Delta E_{\mathrm{CDW}}$ changes from −50.7 to −255.1 meV/f.u. (Table S2). In the monolayer, the CDW and non-CDW phases become nearly degenerate, with the non-CDW phase lower by 7.59 meV/f.u. The CDW monolayer retains $\delta_{\mathrm{CDW}}$ = 0.28 Å and $E_{\mathrm{g}}$ = 9.7 meV, whereas both order parameters vanish in the non-CDW phase. Both monolayer structures are dynamically stable, identifying the monolayer as a critical dimensional regime. In bilayer and bulk $Nb_6S_6$, the CDW reconstruction disappears completely and metallicity is restored.

The suppression of CDW order is accompanied by systematically enhanced interchain coupling (Fig. 4). The Nb–S charge transfer increases from 1.004 e/atom in an isolated CDW chain to 1.051 e/atom in the non-CDW bulk, indicating enhanced ionic character upon assembly. Meanwhile, the interchain binding energy $E_{\mathrm{b}}$, defined as the energy gain upon assembling isolated wires, increases from 0.48 eV/f.u. for two chains to 3.44 eV/f.u. in bulk. This strengthened interchain coupling promotes electronic hopping and itinerancy. To quantify the hopping, we calculated the transverse electronic coherence $\eta$ (Table S2), which increases from 0.60 in the non-CDW monolayer to 0.87 in the bilayer and 0.90 in bulk. These results reveal that the CDW-to-metal transition arises from competition between 1D electron-phonon coupling and interchain hopping, the former stabilizes CDW order in isolated and few-chain limits, whereas the latter progressively dominates with increasing dimensionality, enhancing itinerancy and ultimately collapsing the CDW state. Therefore, the charge order in $Nb_6S_6$ atomic wires is highly tunable through structural stacking and interchain coupling engineering.

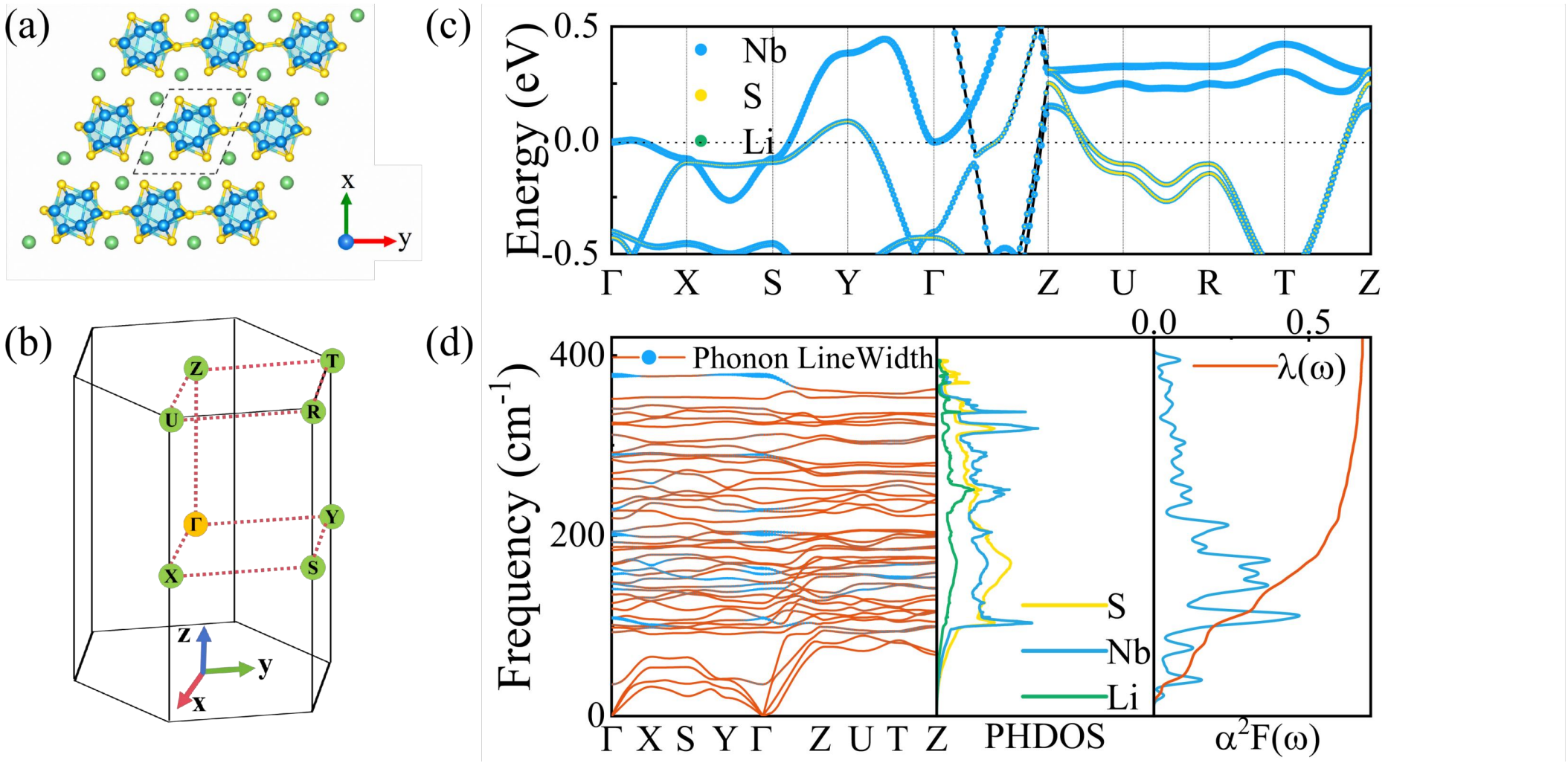

FIG. 5. (a) Atomic structure of $Li_2Nb_6S_6$ compound. Blue, yellow, and green spheres represent Nb, S, and Li atoms, respectively. (b) First Brillouin zone of $Li_2Nb_6S_6$ with the high-symmetry points and the selected reciprocal-space path. (c) Electronic band structure of $Li_2Nb_6S_6$, with the colored symbols denoting the projected weights of Nb, S, and Li states, and the symbol size is proportional to the corresponding projection weight. (d) From left to right: Phonon dispersion, phonon density of states (PHDOS), and Eliashberg spectral function $\alpha^2F(\omega)$ and the electron-phonon coupling constant $\lambda(\omega)$ of $Li_2Nb_6S_6$.

Since CDW order often competes with superconductivity [37–39], its suppression with increasing dimensionality suggests possible superconductivity in bulk $Nb_6S_6$. The bulk consists of AB-type stacked $Nb_6S_6$ chains, shifted by half a unit cell along the chain direction, giving C2h symmetry (Fig. S7). It remains metallic, with Fermi-level states dominated by Nb $4d_{xy}$ and $4d_{z^2}$, and S $3p$ orbitals (Fig. S9), but exhibits small imaginary phonon frequencies below 18.7 cm$^{-1}$. Inspired by experimentally synthesized superconducting quasi-1D $A_2Mo_6X_6$ compounds (A = K, Rb, In, Tl; X = S, Se, Te) [18,40,41], we intercalated Li into the interchain voids to form $Li_2Nb_6S_6$ (Fig. 5a). The $Nb_6S_6$ framework remains largely intact, while the lattice expands by ~3%. Its formation energy is −0.72 eV/f.u., and AIMD confirms thermal stability at 300 K (Fig. S10). The Brillouin zone and high-symmetry path are shown in Fig. 5b. Near the Fermi level, states remain dominated by Nb $4d$ and S $3p$ orbitals, whereas Li-derived states lie well below $E_{\mathrm{F}}$ (Fig. 5c), indicating that Li mainly donates electrons and stabilizes the $Nb_6S_6$ backbone while leaving the low-energy electronic states confined to the quasi-1D framework.

The phonon dispersion in Fig. 5d shows no imaginary phonon frequencies, confirming the outstanding dynamical stability of $Li_2Nb_6S_6$ compound. The strength of EPC can be estimated by using the formula [42]

$$\lambda = \sum_{v,\boldsymbol{q}} \lambda_{v,\boldsymbol{q}} = 2 \int \frac{\alpha^2 F(\omega)}{\omega} d\omega, \tag{3}$$

where $\omega$ is the phonon frequency, $\lambda_{v,\boldsymbol{q}}$ is the EPC constant contributed by the $v_{\text{th}}$ mode at the wave vector $\boldsymbol{q}$, and $\alpha^2 F(\omega)$ is the Eliashberg spectral function [43], defined as

$$\alpha^2 F(\omega) = \frac{1}{2} \sum_{v,\boldsymbol{q}} \delta(\omega - \omega_{v,\boldsymbol{q}}) \frac{\gamma_{v,q}}{\pi \hbar N(E_F) \omega_{v,\boldsymbol{q}}}. \tag{4}$$

A convergence test has been performed by varying the densities of $\boldsymbol{k}$-point and $\boldsymbol{q}$-point meshes (Table S3). The total electron-phonon coupling constant $\lambda$ is computed to be 0.67. The critical temperature $T_c$ for the superconductivity is calculated by using the Allen-Dynes modified McMillan equation [44,45]

$$T_{\text{c}} = \frac{\omega_{\text{log}}}{1.2} \exp \left[ \frac{-1.04(1+\lambda)}{\lambda(1 - 0.62\mu^*) - \mu^*} \right], \tag{5}$$

where the effective screened Coulomb parameter $\mu^*$ is generally taken as 0.1, and the logarithmic average frequency $\omega_{\text{log}}$ is obtained from the phonon dispersion as 156.2 K. A critical temperature of $T_c$ = 4.9 K is predicted for $Li_2Nb_6S_6$, which is even higher than those of the isostructural $A_2Mo_6Se_6$ compounds (A = In, Tl) with $T_c$ of 2–4 K measured by the experiment [40]. The Eliashberg spectral function and cumulative EPC constant $\lambda(\omega)$ show that the dominant EPC contribution arises from low-frequency phonons, where $\lambda(\omega)$ increases most rapidly. The projected phonon density of states attributes these modes mainly to the $Nb_6$ framework, indicating that the Nb sublattice governs superconducting pairing in $Li_2Nb_6S_6$. Accordingly, replacing Mo with Nb in experimentally synthesized $A_2Mo_6Se_6$ compounds may enhance the EPC strength and increase $T_c$. We note that the Allen–Dynes formalism provides an isotropic approximation to electron-phonon pairing [44]. In quasi-1D systems, weak transverse phase stiffness and enhanced phase fluctuations may suppress the temperature for establishing long-range superconducting coherence [38,46]. A more accurate $T_c$ therefore requires a fully anisotropic Migdal–Eliashberg treatment including interchain phase fluctuations [47].

We systematically investigated the CDW instability in $Nb_6S_6$ atomic wires. The single chain develops a trimerized CDW superstructure featuring a rotated $Nb_6$ octahedron, driven by a soft phonon mode at $\boldsymbol{q}_{\text{CDW}} \approx 2/3$ along Γ–Z. Rather than conventional Fermi-surface nesting, the instability originates from strongly momentum-dependent electron-phonon coupling, manifested by the phonon-linewidth maximum at $\boldsymbol{q}_{\text{CDW}}$. With increasing dimensionality, interchain hopping progressively overwhelms intrachain electron-phonon coupling, enhances electronic itinerancy, and suppresses CDW order from few-chain bundles toward monolayer and bulk limits. Li intercalation further stabilizes bulk $Li_2Nb_6S_6$, yielding strong electron-phonon coupling and a higher superconducting $T_c$ than experimentally synthesized Mo-based analogs. These results establish interchain coupling as an effective control parameter for tuning the competition between CDW order and superconductivity, providing a route toward high-$T_c$ quasi-1D superconductors.

## ASSOCIATED CONTENT

### Data Availability Statement

All data that support the findings of this study are included within the article (and any supplementary files).

### Supporting Information

Supplemental Information for definitions of the calculated quantities, additional structural and electronic results, CDW and EPC analyses, phonon dispersions, superconducting-parameter convergence tests, and AIMD simulations.

## AUTHOR INFORMATION

### Corresponding Author

Si Zhou — Guangdong Basic Research Center of Excellence for Structure and Fundamental Interactions of Matter, Guangdong Provincial Key Laboratory of Quantum Engineering and Quantum Materials, School of Physics, South China Normal University, Guangzhou 510006, China; Guangdong–Hong Kong Joint Laboratory of Quantum Matter, Frontier Research Institute for Physics, South China Normal University, Guangzhou 510006, China;

Email: sizhou@m.scnu.edu.cn

### Author

Xing Wei — Guangdong Basic Research Center of Excellence for Structure and Fundamental Interactions of Matter, Guangdong Provincial Key Laboratory of Quantum Engineering and Quantum Materials, School of Physics, South China Normal University, Guangzhou 510006, China; Guangdong–Hong Kong Joint Laboratory of Quantum Matter, Frontier Research Institute for Physics, South China Normal University, Guangzhou 510006, China

Minxin Zeng — Guangdong Basic Research Center of Excellence for Structure and Fundamental Interactions of Matter, Guangdong Provincial Key Laboratory of Quantum Engineering and Quantum Materials, School of Physics, South China Normal University, Guangzhou 510006, China; Guangdong−Hong Kong Joint Laboratory of Quantum Matter, Frontier Research Institute for Physics, South China Normal University, Guangzhou 510006, China

Kaichan Zhong — Guangdong Basic Research Center of Excellence for Structure and Fundamental Interactions of Matter, Guangdong Provincial Key Laboratory of Quantum Engineering and Quantum Materials, School of Physics, South China Normal University, Guangzhou 510006, China; Guangdong−Hong Kong Joint Laboratory of Quantum Matter, Frontier Research Institute for Physics, South China Normal University, Guangzhou 510006, China

Jijun Zhao — Guangdong Basic Research Center of Excellence for Structure and Fundamental Interactions of Matter, Guangdong Provincial Key Laboratory of Quantum Engineering and Quantum Materials, School of Physics, South China Normal University, Guangzhou 510006, China; Guangdong−Hong Kong Joint Laboratory of Quantum Matter, Frontier Research Institute for Physics, South China Normal University, Guangzhou 510006, China

**Author Contributions**

X.W. performed the calculations, analyzed the data, and prepared the manuscript. M.Z. and K.Z. contributed to the calculations and data analysis. J.Z. contributed to the discussion and revision of the manuscript. S.Z. conceived and supervised the project and revised the manuscript. All authors discussed the results and approved the final manuscript.

**Notes**

The authors declare no competing financial interest.

## ACKNOWLEDGMENTS

This work was supported by the National Natural Science Foundation of China (12222403, 12474168, 12534012) and Guangdong Provincial Quantum Science Strategic Initiative (GDZX2401002).